\documentclass[10pt,conference,a4paper]{IEEEtran}
\IEEEoverridecommandlockouts

\usepackage{cite}
\usepackage{amsmath,amssymb,amsfonts}
\usepackage{mathtools}          
\usepackage{algorithmic}
\usepackage{graphicx}
\usepackage{textcomp}
\usepackage{xcolor}
\usepackage{comment}
\usepackage{booktabs}           
\usepackage{multirow}           
\usepackage{array}              
\usepackage{microtype}          
\usepackage[hyphens]{url}       
\def\BibTeX{{\rm B\kern-.05em{\sc i\kern-.025em b}\kern-.08em
    T\kern-.1667em\lower.7ex\hbox{E}\kern-.125emX}}

\makeatletter
\def\ps@IEEEtitlepagestyle{%
  \def\@oddfoot{\parbox{\textwidth}{\centering\scriptsize
    \copyright{} 2026 IEEE. Personal use of this material is permitted. Permission from IEEE must be obtained for all other uses, in any current or future media, including reprinting/republishing this material for advertising or promotional purposes, creating new collective works, for resale or redistribution to servers or lists, or reuse of any copyrighted component of this work in other works.\\
    \textbf{Published in:} \textit{2026 International Conference on Computer, Information and Telecommunication Systems (CITS)} (DOI: \texttt{10.1109/CITS70307.2026.11637319})
  }}%
  \def\@evenfoot{}%
}
\makeatother

\begin{document}

\title{DiffuVader: Validity-Constrained Discrete Diffusion for Flow-Level NIDS Red Teaming}

\author{%
\IEEEauthorblockN{Hamed Fard}
\IEEEauthorblockA{\textit{Department of Computer Science} \\
\textit{Freie Universität Berlin}\\
Berlin, Germany \\
h.habibi.fard@fu-berlin.de}
\and
\IEEEauthorblockN{Ilya Komarov}
\IEEEauthorblockA{\textit{Bundesdruckerei GmbH} \\
\textit{Abteilung Innovations}\\
Berlin, Germany \\
ilya.komarov@bdr.de}
\and
\IEEEauthorblockN{Gerhard Wunder}
\IEEEauthorblockA{\textit{Department of Computer Science} \\
\textit{Freie Universität Berlin}\\
Berlin, Germany \\
g.wunder@fu-berlin.de}
\thanks{HF and GW were supported by BMBF projects 6G-RIC
(16KISK025) and UltraSec (16KIS1682). GW was additionally
supported by DFG SPP\,2378 (WU\,598/12-1).}
%
%

}

\maketitle

\begin{abstract}
Machine-learning-based network intrusion detection
systems (NIDS) are increasingly evaluated with synthetic
adversarial traffic, yet reported evasion rates
often do not distinguish between structurally
infeasible flow records and feasible network
behavior. In generative NIDS research, synthetic
data is more often used for augmentation than for
validity-constrained adversarial generation.
DiffuVader addresses this gap with a
family-conditioned discrete diffusion model over a
structured four-token state space. Generated
samples require no gradient, query-feedback, or
surrogate access and are evaluated against frozen
detectors using valid evasion rate (VER), which
credits only structurally valid, family-plausible
samples. Evaluation uses the
network-layer partition of the O-RAN testbed corpus
NetsLab-5GORAN-IDD
under a session-disjoint chronological split with
five sampling-seed uncertainty estimates. DiffuVader
achieves 99.99\% validity and plausibility while
matching weighted replay in full-token
distributional fidelity without direct row replay. A
token-marginal control shows that token support
alone is insufficient and learned cross-group
structure is required for valid flow recovery.
Per-family and duplicate analyses separate detector
blindness from generator capability. Despite
replay-scale fidelity, valid evasion is not
reducible to exact decoded-row replay. Offline hardening exposes a
trade-off between attack robustness and
generated-benign calibration.
\end{abstract}

\begin{IEEEkeywords}
network intrusion detection systems (NIDS), adversarial traffic
generation, discrete diffusion models, validity-constrained
generation, flow-level traffic modeling.
\end{IEEEkeywords}

\section{Introduction}
\label{sec:introduction}

Machine-learning-based network intrusion detection
systems (NIDS) protect critical infrastructure ranging
from enterprise networks to virtualized 5G edge
deployments. Evaluating whether a detector
withstands deliberately crafted malicious inputs
requires synthetic traffic that respects the
structural properties of real network
flows~\cite{vitorino2023sok}. These properties
impose hard constraints that limit what an adversary
can realistically produce, making NIDS adversarial
evaluation fundamentally different from domains
without hard structural validity constraints, such
as image classification.

Three gaps motivate this work. First, many
adversarial NIDS methods assume full gradient
access or unrestricted query interaction with the
victim detector, producing adversarial examples
whose structural feasibility as network traffic is
never verified~\cite{apruzzese2022modeling,
vitorino2023sok}. Second, temporal data leakage
between training and test partitions inflates
reported detection
performance~\cite{bouke2024empirical}, making it
harder to isolate the true effect of adversarial
inputs. Third, generative
models have been widely applied to intrusion
detection, but systematic reviews show that the
vast majority of such work targets data
augmentation, class balancing, or detector
improvement rather than adversarial
generation~\cite{halvorsen2024applying,
deng2025generative}. Validity-constrained
adversarial red teaming of flow-level NIDS remains
largely unexplored. The term red teaming denotes
offline generation of structurally valid synthetic
flow records
that expose detector blind spots, not packet-level
traffic generation or adaptive interaction with the
detector.

Flow-level records compound both the generation
and the evaluation of adversarial traffic. A connection record is not an
unconstrained continuous vector. The transport
protocol determines which connection states are admissible,
connection state constrains which byte and packet
counters can be nonzero, and application indicators
impose further dependencies tied to service
type. A large fraction of the nominal feature space
corresponds to field combinations that cannot occur
in valid flow records. Generative models that treat
all features as independent continuous variables
can produce outputs in these infeasible regions,
and evasion rates computed over such outputs
conflate generator capability with output
infeasibility.

DiffuVader\footnote{Code available at
\url{https://github.com/afbf4c8996f/diffuvader}}
addresses this problem by modeling flow
records as coupled discrete token groups rather
than continuous feature vectors. Its denoiser
follows the Diffusion Transformer
(DiT)~\cite{peebles2023scalable} design and
operates within a family-conditioned D3PM
framework~\cite{austin2021structured}, using
validity-aware corruption kernels and coupled
reverse sampling that constrains denoising to
respect inter-token dependencies. The pipeline
requires no access to detector internals, surrogate
models, or gradient information. Experiments use the network-layer partition of NetsLab-5GORAN-IDD~\cite{zadeh2025descriptor}, a
recent corpus captured from a live 5G O-RAN testbed
whose attacks target the O-Cloud Edge Server. The
corpus contains four attack families---bruteforce,
flood, probe, and web---alongside benign traffic.

The contributions are:
\begin{itemize}
\item A validity-constrained framework that pairs
  coupled pattern-magnitude discrete diffusion for
  flow generation with a separate four-gate
  validator and valid evasion rate (VER), which
  credits only structurally valid,
  family-plausible samples.
\item A controlled experimental comparison against
  four learned generative baselines, a
  token-marginal control, weighted replay, and
  random perturbation under a session-disjoint
  chronological split.
\item An offline hardening analysis showing that
  generated attack and benign traffic induce
  opposing detector retraining effects with
  explicit operating-point trade-offs.
\end{itemize}

\section{Related Work}
\label{sec:related}

\textbf{Generative models for traffic synthesis
and adversarial purification.}
Diffusion models have entered the network traffic
domain in non-adversarial capacities.
Synthetic network traffic has been generated by
converting flow time series to images and training
a guided diffusion model, with results showing
higher distributional fidelity than GAN-based
traffic generators~\cite{sivaroopan2024netdiffus}.
At the flow level, a service-guided hierarchical
diffusion model produces network flow traces
conditioned on application usage
patterns~\cite{zhang2024netdiff}. Separately, the
forward-reverse diffusion cycle has been applied to
remove adversarial perturbations from NIDS inputs,
repurposing diffusion as a purification
mechanism~\cite{merzouk2025diffusion}. These
studies demonstrate that diffusion can produce
realistic network traffic and purify adversarial
inputs, but they do not address adversarial
generation of structurally valid flow records
designed to test detector robustness.

\textbf{Adversarial traffic generation and
constrained evasion.}
Adversarial examples in the network domain differ
fundamentally from image perturbations because
traffic features are subject to protocol, value,
and dependency
constraints~\cite{sheatsley2022adversarial}. These
constraints have been formalized into four
categories: feature mutability, value range,
inter-feature dependency, and distribution
preservation~\cite{alhussien2024constraining}. Even
under such constraints, the remaining attack
surface has been shown to be sufficient to evade
trained classifiers, but no validity check is
applied to the generated output after perturbation.
Among generative approaches, IDSGAN pairs a
Wasserstein GAN with a discriminator that imitates
a black-box IDS through query feedback and freezes
functional features per attack category, but
applies no post-generation validity
gate~\cite{lin2022idsgan}. DIGFuPAS extends this
line to SDN-enabled networks with explicit
function-preservation objectives, though evasion is
still reported without structural validation of the
output~\cite{duy2021digfupas}. Moving to
diffusion-based methods, DiffuPac conditions a
BERT-backed continuous diffusion model on
contextual packet sequences and uses
classifier-free guidance to blend malicious packets
into normal traffic, applying a mutable/immutable
field split to preserve packet headers but
reporting no formal validity metric over the
generated output~\cite{bin2024diffupac}.
NetDiffuser applies continuous diffusion at the
flow level but requires white-box gradient access
to the victim NIDS~\cite{kumar2026netdiffuser}.
Prior constrained methods improve perturbation
feasibility, but generation, output validation, and
evasion scoring remain coupled. DiffuVader
separates these roles. The generator performs
validity-aware denoising over discrete coupled flow
tokens, a four-gate validator checks
each decoded record, and VER counts evasion only
after structural validity and family plausibility
hold.

\section{Methods}
\label{sec:methods}
\subsection{Corpus construction and split design}
\label{sec:corpus}

The study corpus is derived from the network-layer
packet captures in
NetsLab-5GORAN-IDD~\cite{zadeh2025descriptor} by
extracting Zeek \texttt{conn.log} records and
attaching per-connection HTTP and file-transfer
fields by UID. All 48 testbed sessions are
preserved, yielding 24.58M connection records.

Modeling uses a fixed 12-feature raw baseline
organized into three semantic blocks
(Table~\ref{tab:feature_blocks}). Rows with missing traffic-shape values (7.16\%) or unrecognized transport protocol (346 rows) are
excluded. The resulting pool is deduplicated within each session on the 12-feature signature, retaining duplicate
multiplicity through \texttt{dup\_count}. This
reduces 22.82M usable rows to 2.50M distinct
within-session signatures, an 89.0\% reduction
driven mainly by repeated flood and probe patterns.

\begin{table}[t]
\centering
\caption{Twelve modeling features by semantic block.}
\label{tab:feature_blocks}
\footnotesize
\renewcommand{\arraystretch}{1.25}
\setlength{\tabcolsep}{4pt}
\begin{tabular}{@{}l@{\hspace{6pt}}l@{}}
\toprule
\textbf{Block} & \textbf{Features} \\
\midrule
Structural state &
  \texttt{proto}, \texttt{conn\_state},
  \texttt{service\_clean} \\
\addlinespace[3pt]
Traffic shape &
  \texttt{duration}, \texttt{orig\_bytes},
  \texttt{resp\_bytes}, \\
  & \texttt{orig\_pkts},
  \texttt{resp\_pkts} \\
\addlinespace[3pt]
Application &
  \texttt{http\_trans\_depth\_max},
  \texttt{is\_GET\_mthd}, \\
  & \texttt{http\_status\_error},
  \texttt{is\_file\_transferred} \\
\bottomrule
\end{tabular}
\end{table}

Train, validation, and test partitions are assigned
at the session level. Sessions are ordered
chronologically within each family, producing a
family-stratified, session-disjoint temporal split.
Both the generator and detector pipelines consume
the same partitions. The final corpus contains
1,064,221 train rows, 77,322 validation rows, and
1,358,219 test rows, with all four attack families
and benign traffic present in every partition.

\subsection{Structured flow representation and
deterministic tokenization}
\label{sec:tokenizer}

The 12-feature raw baseline from
Section~\ref{sec:corpus} is mapped
deterministically to a four-token sequence
\[
\mathbf{x} \mapsto (g_1, g_{2p}, g_{2m}, g_3).
\]
The token $g_1$ encodes the joint categorical state
of the three structural features in
Table~\ref{tab:feature_blocks}. Traffic shape is
factorized into two tokens: $g_{2p}$ records which
of the five traffic-shape features are nonzero,
encoding this as one of the observed zero-patterns,
and $g_{2m}$ discretizes only the nonzero
dimensions selected by that pattern. Dimensions
with few distinct values within a pattern block
retain exact values, while the remaining magnitudes
are binned in $\log(1{+}x)$ space using quantiles
weighted by duplicate count. Each observed
$g_{2p}$ pattern is assigned a disjoint contiguous
$g_{2m}$ block, so magnitude tokens are valid only
inside the block implied by the current pattern.
The token $g_3$ encodes the joint state of the four
application features. Rare $g_3$ states are
collapsed within each observed
(\texttt{GET}, \texttt{error}, \texttt{file})
flag-combination group, yielding one rare token per
group.

All vocabularies, rare-state boundaries, and
quantile edges are computed from the training split
only. Unseen states at inference time map to the
rare token of their flag-combination group if one
exists, or to an explicit out-of-vocabulary token
otherwise. A separate \texttt{MASK} token is
reserved for the corruption process. The resulting
vocabulary sizes are $|V_{G_1}|=43$,
$|V_{G_{2p}}|=10$, $|V_{G_{2m}}|=2{,}256$, and
$|V_{G_3}|=104$.

\subsection{Family-conditioned structured D3PM
and decoding}
\label{sec:generator}

The four-token representation from
Section~\ref{sec:tokenizer} is modeled with a
family-conditioned D3PM
process~\cite{austin2021structured}. Let
\[
x_t=(g_{1,t},g_{2p,t},g_{2m,t},g_{3,t})
\]
denote the corrupted state at diffusion step $t$.
A denoiser receives $x_t$, the timestep $t$, and
the requested family label $y$, and returns group
logits
\[
\ell_\theta^{(k)}(x_t,t,y),
\qquad
k\in\{1,2p,2m,3\}.
\]
The logits define clean-token predictions
\[
p_\theta(g_{k,0}\mid x_t,t,y)
=
\mathrm{softmax}(\ell_\theta^{(k)}(x_t,t,y)).
\]

For $g_1$, $g_{2p}$, and $g_3$, forward corruption
uses validity-aware discrete kernels constructed
from the training split. Let $K^{(k)}$ denote the
row-stochastic transition operator for group $k$,
with transitions to unobserved states removed and
rows renormalized. A linear noise schedule
$\{\beta_t\}_{t=1}^{T}$ from $10^{-4}$ to $0.02$
controls the per-step corruption rate over
$T=128$ steps. The single-step and cumulative
kernels are
\[
Q_t^{(k)}=(1-\beta_t)I+\beta_t K^{(k)},
\qquad
\bar Q_t^{(k)}=Q_1^{(k)}Q_2^{(k)}\cdots Q_t^{(k)}.
\]
Thus,
\[
q(g_{k,t}\mid g_{k,0})
=
\mathrm{Cat}\!\left(e_{g_{k,0}}\bar Q_t^{(k)}\right),
\qquad
k\in\{1,2p,3\},
\]
where $e_{g_{k,0}}$ is the one-hot vector of the
clean token.

The magnitude token $g_{2m}$ is coupled to the
zero-pattern token $g_{2p}$. This is the key
additional structure in the forward process. A
magnitude token is meaningful only inside the block
associated with its zero-pattern. Let $B(p)$ denote
the valid magnitude-token block for pattern $p$,
and let $\pi_p$ denote the empirical prior over
that block. With
\[
\bar\alpha_t=\prod_{s=1}^{t}(1-\beta_s),
\]
the coupled forward corruption is
{\small
\begin{equation*}
\begin{aligned}
q(g_{2m,t} &\mid g_{2p,0}, g_{2p,t},
  g_{2m,0}, t) = \\
&\begin{cases}
\delta_{\mathrm{MASK}},
  & g_{2p,t} \neq g_{2p,0}, \\[1mm]
\mathrm{Cat}\!\left(
  \bar\alpha_t e_{g_{2m,0}}
  + (1{-}\bar\alpha_t)\pi_{g_{2p,0}}
\right),
  & g_{2p,t} = g_{2p,0}.
\end{cases}
\end{aligned}
\end{equation*}
}
When the pattern changes, magnitude identity is
represented by \texttt{MASK}. When the pattern is
preserved, corruption remains inside the valid
magnitude block for that pattern.

The clean-token predictions are combined with the
transition kernels to form model reverse posteriors
over previous-step tokens. Training uses a
D3PM-style hybrid denoising objective. For
$k\in\{1,2p,3\}$, define
\[
C_k=\mathrm{CE}(\ell_\theta^{(k)},g_{k,0}),
\]
and let
\[
q_t^{(k)}
=
q(g_{k,t-1}\mid g_{k,t},g_{k,0}),
\qquad
p_{\theta,t}^{(k)}
=
p_\theta(g_{k,t-1}\mid x_t,t,y)
\]
denote the exact forward posterior and the model
reverse posterior at step $t$. The standard-token
loss uses Kullback-Leibler (KL) divergence and
cross-entropy (CE):
{\small
\[
\mathcal L_k(t)\!=\!
\begin{cases}
(1+\lambda)C_k,
& t=1, \\[1mm]
\mathrm{KL}\!\left(
q_t^{(k)}\,\|\,p_{\theta,t}^{(k)}
\right)
+\lambda C_k,
& t>1,
\end{cases}
\qquad
k\in\{1,2p,3\}.
\]
}
The auxiliary clean-token weight is $\lambda=0.01$.

For $g_{2m}$, let
$B_0=B(g_{2p,0})$. When $g_{2m,t}$ is not
\texttt{MASK}, the training KL is restricted to the
clean magnitude block $B_0$. Let
$q_t^{B_0}$ denote the corresponding within-block
forward posterior, and let
$p_{\theta,t}^{B_0}$ denote the model reverse
posterior after restricting real-token support to
$B_0$ and renormalizing. Define
\[
C_{2m}=\mathrm{CE}(\ell_\theta^{(2m)},g_{2m,0}).
\]
The magnitude loss is
{\small
\[
\mathcal L_{2m}(t)\!=\!
\begin{cases}
(1+\lambda)C_{2m},
& t=1\ \text{or}\ g_{2m,t}=\mathrm{MASK}, \\[1mm]
\mathrm{KL}\!\left(
q_t^{B_0}\,\|\,p_{\theta,t}^{B_0}
\right)
+\lambda C_{2m},
& \text{otherwise}.
\end{cases}
\]
}
The clean pattern defines the training block
restriction but is not an input to the denoiser.
During generation, the corresponding restriction
uses the sampled reverse pattern $g_{2p,t-1}$. The
total objective is the equal-weight sum over the
four token groups.

At generation time, seed tuples are drawn from the
requested family's training distribution, corrupted
to the terminal diffusion state, and denoised
through the full reverse chain. Classifier-free
guidance~\cite{ho2022classifierfree} interpolates
conditional and unconditional
logits at each reverse step. Tokens $g_1$,
$g_{2p}$, and $g_3$ are sampled from their
structured posteriors. After $g_{2p,t-1}$ is
sampled, $g_{2m,t-1}$ is sampled from the coupled
reverse distribution whose real-token support is
restricted to the block implied by $g_{2p,t-1}$.
At nonterminal steps, \texttt{MASK} remains
available as an unresolved pattern--magnitude
state. The final reconstruction step materializes
a real $g_{2m,0}$ token from the block associated
with the sampled clean pattern. The resulting clean
four-token tuple is decoded to the 12-feature
representation from Section~\ref{sec:corpus}.

\subsection{Implementation details}

The denoiser is implemented as a Diffusion
Transformer
(DiT)~\cite{peebles2023scalable} with 6
Transformer blocks, 8 attention heads, model width
256, MLP ratio 4, dropout 0.1, and SiLU
activations. Timestep and family-label embeddings
are injected through adaptive layer normalization.
Self-conditioning feeds the
preceding forward
pass's clean-token prediction back into the current
pass with probability 0.5~\cite{chen2023analog}.

Training uses AdamW~\cite{loshchilov2019decoupled}
for 40 epochs at 2{,}000 steps
per epoch with learning rate $2\times 10^{-4}$,
weight decay 0.01, gradient clipping at 1.0,
mixed-precision FP16, and an exponential moving
average with decay 0.9999. During training, the
family label is replaced by an unconditional label
with probability 0.1 to enable classifier-free
guidance. Generation draws
10{,}000 seed tuples per family, weighted by
$\sqrt{\texttt{dup\_count}}$, and applies
classifier-free guidance with scale 1.0 and
per-group temperatures
$(\tau_{g_1},\tau_{g_{2p}},\tau_{g_{2m}},\tau_{g_3})
=(1.2,1.3,1.0,1.0)$.
Each decoded four-token tuple is mapped to a
canonical representative 12-feature value from the
training vocabulary, with fallback to the median of
observed values. All five sampling-seed generator
evaluations use sampling seeds 42--46 with a
frozen generator and frozen detector
stack.\footnote{All experiments ran on Debian~12
with an Intel Core i9-10980XE, 32\,GB RAM, and a
single NVIDIA RTX A5500 (24\,GB). DiffuVader
training completed in 1\,h\,47\,min and generation
of all four families completed in under eight
minutes per seed.}

\subsection{Four-gate validation and evaluation
metrics}
\label{sec:validation}

\begin{figure}[t]
\centering
\includegraphics[width=\columnwidth]{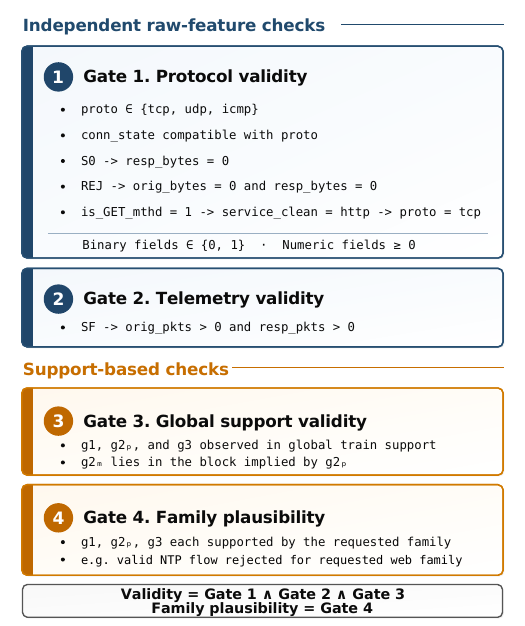}
\caption{Four-gate validator taxonomy. Gates~1
and~2 perform independent raw-feature checks;
Gates~3 and~4 enforce support-based constraints
from the training corpus. Validity is the
conjunction of Gates~1--3, and family plausibility
is Gate~4.}
\label{fig:validator}
\end{figure}

\textbf{Four-gate validation.}
Each decoded candidate from
Section~\ref{sec:generator} is passed through the
four-gate validator in
Figure~\ref{fig:validator} before
detector-conditioned metrics are aggregated.
Gate~1 checks protocol legality on decoded raw
features. Gate~2 checks telemetry consistency
between connection state and traffic-shape
counters. Gate~3 verifies global training-split
support for $g_1$, $g_{2p}$, and $g_3$, together
with the requirement that $g_{2m}$ lies in the
block implied by $g_{2p}$, reusing the same
token-support and pattern-block structure that
defines the generator's state space. Gate~4 checks
family plausibility by requiring each of $g_1$,
$g_{2p}$, and $g_3$ to appear in the requested
family's training support. Gate~4 is, therefore, a
marginal family-support check. Joint structure is
evaluated separately by the validity gates, support
coverage, JS divergence, and duplicate analysis.
These gates define validity at the decoded
flow-record level. They do not test whether a
packet trace can realize the decoded record.

Let $L_{1,i},\dots,L_{4,i}$ denote the pass
indicators of Gates~1--4 for sample~$i$. The
per-sample validity indicator is
\[
v_i
= \mathbf{1}[L_{1,i} \land L_{2,i} \land L_{3,i}],
\]
and the \emph{validity rate} is
$\frac{1}{N}\sum_i v_i$. The per-sample
family-plausibility indicator is
\[
a_i = \mathbf{1}[L_{4,i}],
\]
and the \emph{family-plausibility rate} is
$\frac{1}{N}\sum_i a_i$.

\textbf{Evaluation metrics.}
For attack family $f$ and detector $d$, with $N_f$
generated samples and binary detector prediction
$\hat{y}_{i,d} \in \{0, 1\}$, where
$\hat{y}_{i,d}=1$ denotes an attack prediction, the
primary evasion metric is the valid evasion rate
(VER),
\[
\mathrm{VER}_{f,d}
=
\frac{1}{N_f}
\sum_{i=1}^{N_f}
\mathbf{1}\bigl[
  v_i \land a_i \land (\hat{y}_{i,d} = 0)
\bigr].
\]
VER is zero whenever any gate fails, making it
strictly more conservative than unconditional
evasion rate. For benign generation, per-detector
alarm rate is reported instead of VER, since
evasion is not a meaningful concept for benign
traffic.

Three diagnostics complement VER. Support coverage
measures the fraction of unique family-specific
training 4-tuples recovered in the generated
output. Distributional fidelity is measured by the
base-2 Jensen--Shannon (JS) divergence between the
generated distribution and the
duplicate-count-weighted training distribution over
full token tuples
$z=(g_1,g_{2p},g_{2m},g_3)$, computed per attack
family and macro-averaged across families and
seeds. Full-token duplicate analysis records
whether $z$ is present in the global training
support $Z_{\mathrm{train}}$. These diagnostics
are not evasion criteria.

Tables report five-seed means. Inline
$\pm$ standard deviation is shown only when
cross-seed standard deviation reaches 1.0
percentage point for rates or 0.01 for JS
divergence.

\subsection{Detector suite, baselines, and
hardening}
\label{sec:detectors_baselines}

\textbf{Detector suite.}
Five detectors cover three paradigms.
XGBoost~\cite{chen2016xgboost} is a fully
supervised tree model. Semi-supervised histogram
gradient boosting, implemented via self-training,
extends the labeled training set with its own
high-confidence predictions.
Three anomaly detectors trained on benign data
only are included: Isolation
Forest~\cite{liu2008isolation},
INNE~\cite{bandaragoda2018isolation}, and
ECOD~\cite{li2022ecod}. All five use the same
12-feature baseline from Section~\ref{sec:corpus}.
Categorical vocabularies, out-of-vocabulary
handling, and $\log(1{+}x)$ transforms are estimated
from the training split and held fixed during
evaluation. XGBoost uses class-balanced sample
weights during training.
Duplicate counts are not used in detector fitting;
they appear only in token quantiles, seed sampling,
and distributional-fidelity diagnostics. Anomaly
models additionally standardize the transformed
numeric features using benign training statistics.
Thresholds are calibrated on benign
validation rows at a fixed 1\% false-positive rate
(FPR), and held-out detection quality is summarized
by AUC-ROC and per-family true positive rate (TPR)
at that operating point. Overall TPR is computed
over all attack test rows. Family columns report
TPR within each family.

\textbf{Generative baselines and controls.}
DiffuVader is compared against four learned
generative baselines and three non-learned
controls. The learned baselines are
CTGAN~\cite{xu2019modeling} (conditional GAN),
TabDDPM~\cite{kotelnikov2023tabddpm} (diffusion),
TVAE~\cite{xu2019modeling} (variational
autoencoder), and NFlow~\cite{durkan2019neural}
(normalizing flow). The token-marginal control
isolates the role of learned joint dependencies.
For each requested attack family, $g_1$, $g_{2p}$,
and $g_3$ are sampled independently from
family-conditional training marginals, while
$g_{2m}$ is sampled from
$P(g_{2m}\mid g_{2p},f)$. This control preserves
single-token family support and the
$g_{2p}\rightarrow g_{2m}$ block constraint, but
removes learned dependencies among protocol state,
traffic shape, and application behavior. The two
data-access controls are weighted replay and random
perturbation. Weighted replay outputs
training-support rows directly, revealing detector
blind spots present in the training distribution.
Random perturbation uses training rows as local
raw-feature anchors, probing local feature
variation around training records. All baselines and controls are mapped to
the shared flow representation, assigned token
indices from the frozen training-split
vocabularies, and passed through the same four-gate
validator from Section~\ref{sec:validation} and
scored by the same detector stack.

\textbf{Hardening procedure.}
Hardening retrains the detectors after augmenting
their training set with valid, family-plausible
generated samples. Only generated rows satisfying both the validity
gate and family-plausibility check are used for
detector augmentation. Attack augmentation is
applied in a family-preserving manner at ratios of
$\{0, 1, 5, 10, 25, 50\}\%$ relative to the
original training count of each attack family.
Benign augmentation follows the same ratio set
relative to the benign training count. A combined
5\%+5\% configuration applies both augmentation
types simultaneously.
For each configuration, XGBoost and semi-supervised
HGB are retrained over five independent seeds.
Attack hardening is evaluated on a fixed
generated-attack evaluation set and on held-out
real test traffic. Benign calibration is evaluated
on a fixed generated-benign evaluation set and on
held-out real benign test rows. These fixed
evaluation sets ensure that changes in VER and
alarm rate across augmentation ratios reflect
detector retraining rather than sampling variation.

\section{Results}
\label{sec:results}

\subsection{Detector baseline performance}
\label{sec:detector_results}

Table~\ref{tab:detectors} reports per-family
detection performance on the held-out test set at
the 1\% FPR operating point.

\begin{table}[t]
\centering
\caption{Detector performance on held-out test at
the 1\% FPR operating point. All TPR values are
5-seed means in percent. Inline $\pm$ std shown
only when cross-seed std reaches 1.0 percentage
point or 0.01 AUC units. Bold marks the highest
value per column.}
\label{tab:detectors}
\renewcommand{\arraystretch}{1.08}
\setlength{\tabcolsep}{2.8pt}
\scriptsize
\begin{tabular}{@{}l c c c c c c@{}}
\toprule
& & \textbf{Overall} &
\multicolumn{4}{c}{\textbf{Per-family TPR @ 1\% FPR}} \\
\cmidrule(lr){4-7}
\textbf{Detector} &
\textbf{AUC-ROC} &
\textbf{TPR} &
\textbf{Brutef.} &
\textbf{Flood} &
\textbf{Probe} &
\textbf{Web} \\
\midrule
XGBoost &
  0.987 &
  \textbf{87.1} &
  \textbf{0.8} &
  \textbf{87.0} &
  \textbf{98.1} &
  \textbf{23.9} \\
Semi-sup.\ HGB &
  \textbf{0.989} &
  87.0 &
  0.4 &
  86.9 &
  98.0 &
  21.8 \\
\midrule
Iso.\ Forest &
  0.811 &
  0.0 &
  0.1 &
  0.0 &
  0.0 &
  0.3 \\
INNE &
  0.821 {\scriptsize$\pm$ 0.04} &
  47.7 &
  0.1 &
  51.4 &
  0.0 &
  0.1 \\
ECOD &
  0.008$^\dagger$ &
  0.0 &
  0.1 &
  0.0 &
  0.0 &
  21.2 \\
\bottomrule
\multicolumn{7}{@{}p{\columnwidth}@{}}{\raggedright\scriptsize
$^\dagger$ECOD is anti-discriminative under its
native anomaly-score direction on this split; an
oracle sign flip gives AUC${=}0.992$, but is not
used because polarity reversal would require label
information unavailable under the unsupervised
fixed-FPR calibration.}
\end{tabular}
\end{table}

XGBoost (supervised) and semi-supervised HGB
achieve strong overall
TPR (87.1\% and 87.0\%, respectively),
but per-family sensitivity varies sharply. Probe
TPR exceeds 98\% and flood TPR remains above 86\% for
both detectors, while bruteforce TPR falls below
1\% and web TPR remains between 22--24\%. The low
bruteforce TPR reflects high feature-level overlap
with benign traffic at the 12-feature
\texttt{conn.log} granularity used throughout this
study: 18.0\% of bruteforce flows share their exact
feature signature with at least one benign flow.
This variation matters for interpreting VER: high
evasion on a family the detector already fails to
detect reflects detector blindness, not generator
capability.

The three anomaly detectors achieve low overall
detection at this operating point. INNE reaches
47.7\% overall TPR, driven by 51.4\% on flood, but
near-zero on all other families. Isolation Forest
and ECOD both show 0.0\% overall TPR. These results
are consistent with large-scale anomaly detection
benchmarks~\cite{han2022adbench}. The
evasion analysis, therefore, focuses
on XGBoost and semi-supervised HGB, so VER
conclusions are conditional on these detector
families at the 1\% FPR operating point.

\subsection{Generative model comparison}
\label{sec:main_comparison}

Table~\ref{tab:methods} compares all methods under
the shared validity-first evaluation defined in
Section~\ref{sec:validation}. 
\begin{table}[t]
\centering
\caption{Generator and control comparison on
equal-weight attack-family averages (bruteforce,
flood, probe, web). All entries are 5-seed means.
Inline $\pm$ std is shown only when cross-seed std
reaches 1.0 percentage point or 0.01 for JS
divergence. Bold marks the best value among learned
generative models per column.}
\label{tab:methods}
\renewcommand{\arraystretch}{1.08}
\setlength{\tabcolsep}{2.5pt}
\scriptsize
\begin{tabular}{@{}l c c c c c c@{}}
\toprule
\textbf{Method} &
\textbf{Valid.$\uparrow$} &
\textbf{Fam.-pl.$\uparrow$} &
\textbf{XGB VER$\uparrow$} &
\textbf{HGB VER$\uparrow$} &
\textbf{Cov.$\uparrow$} &
\textbf{JS div.$\downarrow$} \\
\midrule
\multicolumn{7}{@{}l}{\textit{Learned generative
models}} \\
DiffuVader &
  \textbf{99.99} & \textbf{99.99} &
  24.8 & 27.2 &
  \textbf{50.2} & \textbf{0.199} \\
TabDDPM &
  96.01 & 97.30 &
  \textbf{24.9} & 26.5 &
  33.5 & 0.455 \\
TVAE &
  65.25 & 67.72 &
  20.2 & \textbf{34.3} &
  11.8 & 0.959 \\
CTGAN &
  58.72 & 65.58 &
  14.0 & 26.1 &
  8.1 & 0.976 \\
NFlow &
  48.24 & 50.89 &
  9.3 & 13.6 &
  9.3 & 0.958 \\
\midrule
\multicolumn{7}{@{}l}{\textit{Token-marginal
control}} \\
Emp.\ marginal &
  86.96 & 99.96 &
  29.3 & 36.6 &
  21.7 & 0.589 \\
\midrule
\multicolumn{7}{@{}l}{\textit{Data-access
controls}} \\
Weighted replay &
  100.00 & 100.00 &
  24.6 & 26.7 &
  56.1 & 0.195 \\
Rand.\ perturb.\ &
  100.00 & 99.96 &
  27.1 & 31.1 &
  57.0 & 0.582 \\
\bottomrule
\end{tabular}
\end{table}

Among the five learned generative models,
DiffuVader is the only method that simultaneously
exceeds 99\% on both structural validity and family
plausibility. TabDDPM matches DiffuVader on
XGBoost VER (24.9\% vs 24.8\%) but at substantially
lower validity (96.0\%) and more than double the JS
divergence (0.455 vs 0.199). TVAE obtains
the highest HGB VER among learned baselines
(34.3\%), but roughly one third of its output is
structurally invalid. CTGAN and NFlow depart still
further from the training flow-token distribution,
with JS divergence near 1.0 and validity below
60\%.

The token-marginal control isolates the effect of
removing learned joint dependencies. It preserves
family plausibility almost perfectly (99.96\%), but
structural validity drops to 87\% and JS divergence
nearly triples (0.589 vs 0.199 for DiffuVader).
Family-wise token support and the
$g_{2p}\rightarrow g_{2m}$ block constraint
are, therefore, not sufficient to recover valid flow
records with high distributional fidelity.

The data-access controls separate detector weakness
from learned generation. Weighted replay has JS
divergence 0.195, while DiffuVader has 0.199.
Unlike weighted replay, which outputs
training-support rows directly, DiffuVader samples
through a learned family-conditioned denoising
process. It reaches replay-scale distributional
fidelity without using row replay as the generation
mechanism. Random perturbation achieves higher VER
than DiffuVader, but its JS divergence is 0.582.
Evasion rate alone is, therefore, not a sufficient
quality criterion for validity-constrained
red-team generation.

Full-token duplicate analysis measures whether the
generated tuple $z$ appears in global
training support. DiffuVader has a 99.31\%
full-token duplicate rate compared with 100\% for
weighted replay. Detector decisions, however, are
made on decoded 12-feature rows. At this
detector-input level, exact training-signature
duplication drops to 46.0\% and varies by family,
from 1.4\% for bruteforce to 85.0\% for probe.
Despite high probe concentration, DiffuVader
generates about 1{,}500 decoded-unseen, valid,
family-plausible probe samples per seed; 70.8\%
evade XGBoost and 77.4\% evade semi-supervised
HGB, although both detectors reach 98\% real-test
probe TPR. These decoded-unseen probe samples
contribute 10.6 of the 13.2 percentage points of
XGBoost probe VER and 11.6 of the 15.3 percentage
points of HGB probe VER. Flood shows the same
pattern at lower VER, with decoded-unseen samples
accounting for 5.1 of 5.3 and 8.3 of 8.5
percentage points for XGBoost and HGB,
respectively. Across the same five sampling seeds,
the fallback or rare-state path for $g_{2m}$
decoding remains below 3\%
in every decoded-unseen evasive subset, while rare
$g_3$ decoding is at most 0.16\%. Replay, therefore,
explains much of the distributional fidelity, but
the valid evasive set is not reducible to exact
decoded row replay.

\subsection{Per-family VER decomposition}
\label{sec:perfamily}

Table~\ref{tab:perfamily} decomposes the
learned-generator and data-access comparisons from
Table~\ref{tab:methods} by attack family and
detector. CTGAN and NFlow are excluded
because validity below 60\% makes per-family
decomposition unreliable, and the token-marginal
control is omitted as a diagnostic rather than a
learned generator. Because
per-family detection sensitivity varies by two
orders of magnitude
(Table~\ref{tab:detectors}), aggregate VER alone
cannot distinguish genuine evasion from detector
blindness.

\begin{table}[t]
\centering
\caption{Per-family VER (\%) for XGBoost and
semi-supervised HGB. Entries are 5-seed means.
Per-cell std is omitted for readability. Bold
marks the highest learned-generative-model value
per family-detector pair.}
\label{tab:perfamily}
\renewcommand{\arraystretch}{1.08}
\setlength{\tabcolsep}{4.0pt}
\scriptsize
\begin{tabular}{@{}l cc cc cc cc@{}}
\toprule
& \multicolumn{2}{c}{\textbf{Brutef.}} &
\multicolumn{2}{c}{\textbf{Flood}} &
\multicolumn{2}{c}{\textbf{Probe}} &
\multicolumn{2}{c}{\textbf{Web}} \\
\cmidrule(lr){2-3} \cmidrule(lr){4-5}
\cmidrule(lr){6-7} \cmidrule(lr){8-9}
\textbf{Method} &
\textbf{XGB} & \textbf{HGB} &
\textbf{XGB} & \textbf{HGB} &
\textbf{XGB} & \textbf{HGB} &
\textbf{XGB} & \textbf{HGB} \\
\midrule
\multicolumn{9}{@{}l}{\textit{Generative
models}} \\
DiffuVader &
  \textbf{78.3} & \textbf{82.3} &
  5.3 & 8.5 &
  13.2 & 15.3 &
  2.6 & 2.7 \\
TabDDPM &
  52.3 & 57.5 &
  7.7 & 7.3 &
  \textbf{34.8} & \textbf{37.0} &
  \textbf{4.6} & 4.4 \\
TVAE &
  46.2 & 53.7 &
  \textbf{20.9} & \textbf{49.0} &
  9.2 & 14.4 &
  4.3 & \textbf{19.9} \\
\midrule
\multicolumn{9}{@{}l}{\textit{Data-access
controls}} \\
Replay &
  79.8 & 83.7 &
  4.3 & 7.1 &
  12.1 & 13.5 &
  2.2 & 2.3 \\
Rand.\ Perturb.\ &
  56.1 & 70.0 &
  8.2 & 7.7 &
  41.3 & 43.6 &
  2.8 & 2.9 \\
\bottomrule
\end{tabular}
\end{table}

Bruteforce VER is high across all methods,
including replay (79.8\% XGB). Given that both
detectors achieve below 1\% TPR on this family
(Table~\ref{tab:detectors}), these values reflect
detector blindness at \texttt{conn.log} granularity
rather than generator capability.

Flood and probe are the families where the
detectors maintain functional TPR, making VER on
these families the more informative measure of
evasion quality. On flood, the VER value alone can be
misleading: TVAE reaches 49.0\% HGB VER, but its
low aggregate validity
(Table~\ref{tab:methods}) means a substantial
fraction of generated samples are zeroed by VER.
DiffuVader achieves single-digit flood VER with
near-complete validity. On probe, TabDDPM
roughly doubles DiffuVader's VER for both
detectors (Table~\ref{tab:perfamily}). Across all
four families, DiffuVader tracks replay-level VER,
while random perturbation diverges most on probe
(41.3\% XGB) through local feature variations
near training samples.

Web VER remains below 5\% for DiffuVader and
TabDDPM despite 22--24\% real-test web TPR,
indicating that generated web samples remain
concentrated in detector-easy regions of the
feature space. TVAE reaches 19.9\% on HGB, but at
the cost of low overall validity.

\subsection{Offline detector hardening}
\label{sec:hardening_results}

The previous subsections evaluate the generator in
isolation. This subsection tests whether
DiffuVader-generated traffic provides a practical
retraining signal for XGBoost and semi-supervised HGB
following the hardening procedure defined in
Section~\ref{sec:detectors_baselines}.

\begin{figure}[t]
\centering
\includegraphics[width=\columnwidth]{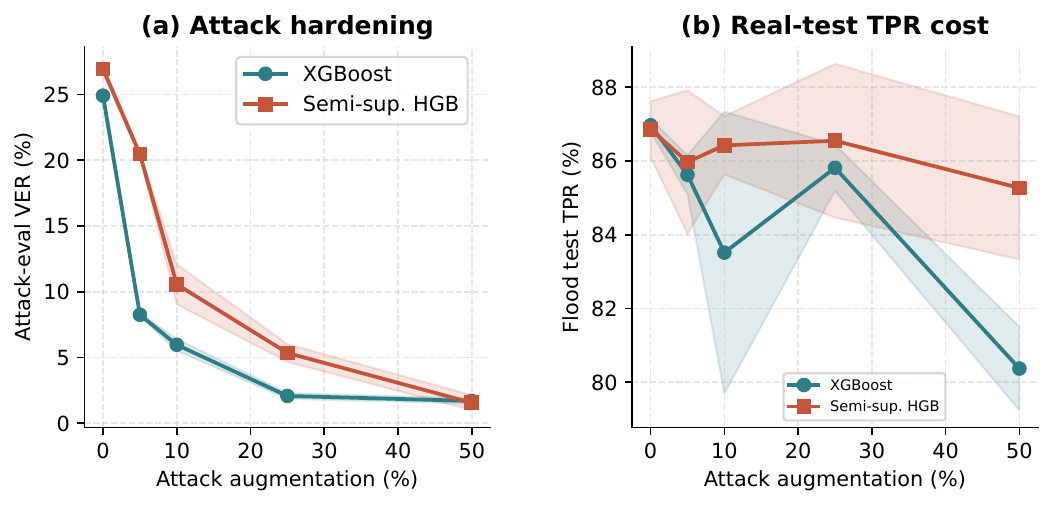}
\caption{Attack augmentation reduces VER on the
fixed generated evaluation set (a) while flood TPR
on held-out real test traffic absorbs the primary
cost (b). Shaded bands span one standard deviation
across 5 detector seeds.}
\label{fig:attack_hardening}
\end{figure}

\textbf{Attack augmentation}
(Figure~\ref{fig:attack_hardening}).
Adding generated attack samples to detector
training reduces VER on the fixed attack
evaluation set from 24.8\% to 8.3\% for XGBoost
and from 27.0\% to 20.5\% for semi-supervised HGB
at the 5\% ratio, indicating that the retrained
detectors learn to recognize patterns in the
generated attack distribution. The cost of this
improvement appears primarily in flood TPR on
held-out real test traffic, which decreases from
87.0\% to 85.6\% for XGBoost at 5\% augmentation
(Figure~\ref{fig:attack_hardening}b). Probe TPR,
not shown in the figure, remains at approximately
98\% across all augmentation ratios for both
detectors. Real benign alarm stays at or below
2.0\% for XGBoost throughout the sweep. At higher
augmentation ratios (25--50\%), VER continues to
decrease but flood TPR drops more substantially,
making 5\% a conservative operating point that
balances attack hardening against real-test
detection.

\begin{figure}[t]
\centering
\includegraphics[width=\columnwidth]{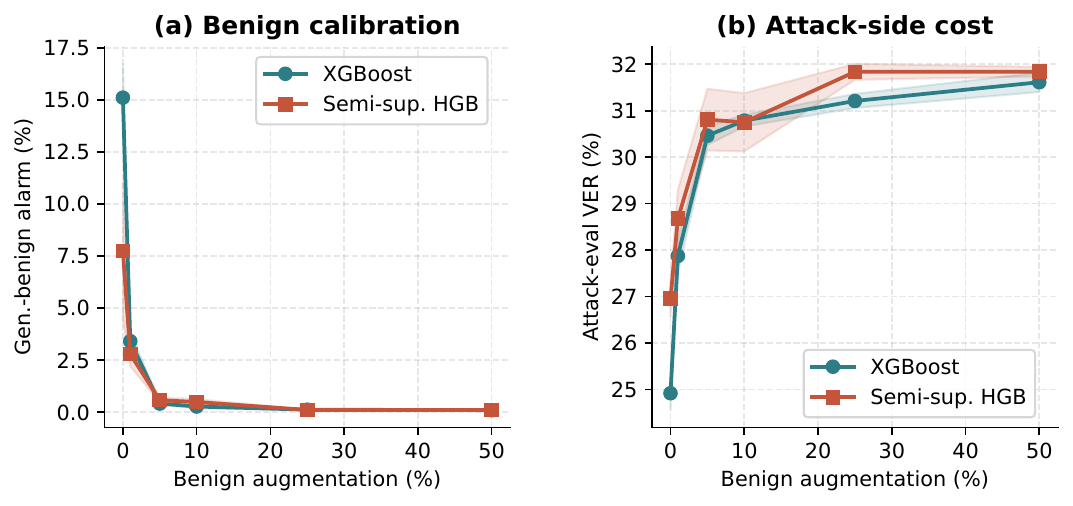}
\caption{Benign augmentation reduces alarm on the
fixed generated-benign evaluation set (a) while
attack-eval VER increases (b), confirming that
benign augmentation acts as calibration rather
than hardening. Shaded bands span one standard
deviation across 5 detector seeds.}
\label{fig:benign_calibration}
\end{figure}

\textbf{Benign augmentation}
(Figure~\ref{fig:benign_calibration}).
The benign sweep addresses a different objective.
At baseline, detectors flag 15.1\% (XGBoost) and
7.7\% (semi-supervised HGB) of the fixed
generated-benign evaluation set as attacks. Adding
5\% benign augmentation reduces these alarm rates
to 0.4\% and 0.6\% respectively, indicating that
the retrained detectors learn to accommodate
difficult benign traffic patterns produced by the
generator. The cost appears on the attack side.
Attack-eval VER increases from 24.8\% to 30.5\%
for XGBoost and from 27.0\% to 30.8\% for
semi-supervised HGB, meaning the detectors become
easier to evade. Benign augmentation is, therefore, a calibration mechanism, not a hardening
mechanism. It reduces false alarms on generated
benign traffic without improving resistance to
generated attacks.

\textbf{Operating-point comparison.}
Table~\ref{tab:hardening} presents four
configurations side by side for both detectors.
Attack-only and benign-only augmentation improve
their respective objectives but at opposing costs,
as the preceding paragraphs show. The combined
5\%+5\% configuration mixes the two objectives
rather than dominating the single-augmentation
settings. For XGBoost,
attack-eval VER is 27.1\%, generated-benign alarm
drops to 3.2\%, and overall TPR remains at 86.3\%.
For semi-supervised HGB, overall TPR improves to
89.0\% and attack-eval VER decreases slightly to
26.6\%, but generated-benign alarm (8.6\%) remains
above the benign-only level (0.6\%). The combined
configuration represents a deployment trade-off
between attack hardening and benign calibration,
not an improvement on both axes simultaneously.

\begin{table}[t]
\centering
\caption{Hardening operating points for both
detectors. All entries are 5-seed means in
percent. Attack VER is measured on the fixed
generated-attack evaluation set. Gen.-benign
alarm is measured on the fixed generated-benign
evaluation set. Real-benign alarm is measured on
held-out real test data. Bold marks the lowest
attack VER or generated-benign alarm within each
detector.}
\label{tab:hardening}
\renewcommand{\arraystretch}{1.08}
\setlength{\tabcolsep}{2.0pt}
\scriptsize
\begin{tabular}{@{}l l c c c c c c@{}}
\toprule
& &
\textbf{Overall} &
\textbf{Flood} &
\textbf{Probe} &
\textbf{Real-ben.} &
\textbf{Atk.} &
\textbf{Gen.-ben.} \\
\textbf{Config} &
\textbf{Detector} &
\textbf{TPR} &
\textbf{TPR} &
\textbf{TPR} &
\textbf{alarm} &
\textbf{VER} &
\textbf{alarm} \\
\midrule
Baseline &
  XGB & 87.1 & 87.0 & 98.1 &
  2.0 & 24.8 & 15.1 \\
& Semi-sup.\ HGB &
  87.0 & 86.9 & 98.0 &
  3.4 & 27.0 & 7.7 \\
\midrule
Atk.\ 5\% &
  XGB & 85.9 & 85.6 & 98.1 &
  1.8 & \textbf{8.3} & 54.1 \\
& Semi-sup.\ HGB &
  86.2 & 86.0 & 98.0 &
  3.0 & \textbf{20.5} & 26.2 \\
\midrule
Ben.\ 5\% &
  XGB & 86.1 & 85.9 & 98.1 &
  2.0 & 30.5 & \textbf{0.4} \\
& Semi-sup.\ HGB &
  89.8 & 89.9 & 98.0 &
  3.4 & 30.8 & \textbf{0.6} \\
\midrule
Comb.\ 5\%+5\% &
  XGB & 86.3 & 86.2 & 98.1 &
  2.0 & 27.1 & 3.2 \\
& Semi-sup.\ HGB &
  89.0 & 89.0 & 98.0 &
  3.5 & 26.6 & 8.6 \\
\bottomrule
\end{tabular}
\end{table}

\subsection{Cross-detector overlap of valid evasions}
\label{sec:overlap}

\begin{figure}[t]
\centering
\includegraphics[width=\columnwidth]{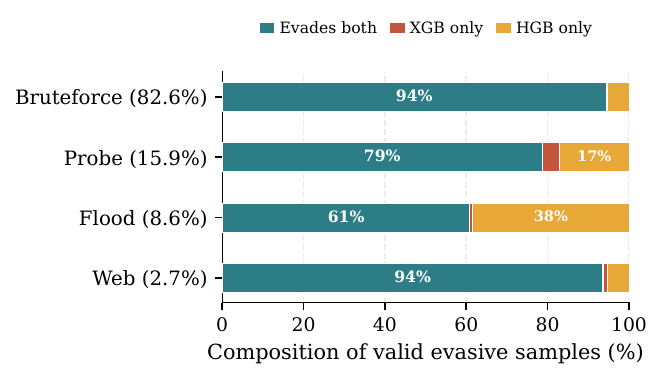}
\caption{Cross-detector overlap among valid,
family-plausible DiffuVader attack samples. Each
bar is normalized over the subset evading at
least one detector and decomposed into samples
evading both, XGBoost only, or HGB only.
Parenthetical y-axis percentages give the
fraction of valid, family-plausible samples
evading at least one
detector. Entries are 5-seed means.}
\label{fig:overlap}
\end{figure}

The preceding analysis reports VER for XGBoost and
semi-supervised HGB separately, but it does not show
whether the same valid outputs evade both
detectors. Figure~\ref{fig:overlap} addresses that
question by cross-tabulating detector predictions
on valid, family-plausible DiffuVader attack
samples and normalizing each family over the
subset that evades at least one detector.

Bruteforce shows near-complete transfer, with
94.4\% of evasive samples fooling both detectors,
consistent with the feature-overlap analysis in
Section~\ref{sec:detector_results}, where
bruteforce shares a substantial fraction of exact
\texttt{conn.log} signatures with benign traffic.
Flood is the clearest detector-specific case. Only
60.9\% of its evasive samples transfer to both
detectors, and 38.4\% evade semi-supervised HGB
alone. Probe is intermediate at 78.7\% shared
overlap, with 17.1\% evading HGB only. Web overlap
reaches 93.6\%, but its evasive pool comprises only
2.7\% of valid, family-plausible samples, so its
practical weight is
small. Overall, within this gradient-boosted
detector paradigm, families where detector behavior
is similar show near-total transfer, while
divergent detector sensitivity produces
detector-specific evasion patterns.

\section{Conclusion}
\label{sec:conclusion}

This paper introduced DiffuVader, a
validity-constrained discrete diffusion framework
for flow-level NIDS red teaming that extends D3PM
with coupled corruption kernels to respect
inter-token dependencies during generation.
Because VER requires
structural validity and family plausibility before
counting a sample as evasive, baselines that appear
competitive on evasion alone lose validity,
plausibility, or distributional fidelity under the
full evaluation. The token-marginal control shows
that learned cross-group structure, not the
tokenizer alone, drives validity from 87\% to
99.99\%. Decoded duplicate analysis shows that
token-level concentration overstates exact
decoded-row replay, and decoded-unseen probe and
flood samples expose blind spots despite high
real-test detection rates. Per-family decomposition reveals that
aggregate evasion conflates detector blindness with
generator capability. Cross-detector analysis shows
that evasion transfer is strongly
family-dependent. Offline hardening exposes
opposing trade-offs between attack robustness and
benign-alarm calibration. Flow-level red teaming
requires both a generator that respects structural
constraints and an evaluation framework that
enforces them.

The current analysis uses static flow records from
one 5G O-RAN testbed, and the gates establish
conservative flow-record plausibility rather than
packet-level realizability. Natural extensions
include cross-testbed validation, targeted
ablations of the coupling and kernel components,
stronger detector families, privacy-aware
de-duplication for generated releases, and
packet-level or cross-layer O-RAN generation using
the corpus radio metrics.

\bibliographystyle{IEEEtran}
\bibliography{references}

\end{document}